\documentclass[twoside,british,a4paper,twocolumn]{article}

\usepackage{amsmath}
\usepackage{amsfonts}
\usepackage{amssymb,upref}
\usepackage{tgheros} 
\usepackage{tgtermes} 
\usepackage{anyfontsize}
\usepackage{xcolor}
\usepackage{graphicx}
\usepackage{enumitem}
\usepackage{subfig}
\usepackage{siunitx}

\graphicspath{{./}{../}{../../}}

\usepackage{balance}

\usepackage[utf8]{inputenc}
\usepackage[T1]{fontenc}

\usepackage{isodate}
\cleanlookdateon

\usepackage{orcidlink}

\usepackage{lettrine}
\pdfmapfile{=montserrat.map} 

\usepackage{lipsum}

\usepackage{newtxmath}

\usepackage{geometry}
\usepackage{fancyhdr}

\fancypagestyle{firstpagestyle}
\usepackage{titlesec}
\titleformat{\section}[block]{\bfseries\upshape\sffamily\boldmath}{}{0.em}{}
\titleformat{\subsection}[block]{\upshape\sffamily\boldmath}{}{0.em}{}
\titlespacing*{\section}{0pt}{0.8em plus 0ex minus 0ex}{0em plus 0.ex}

\usepackage{titling}
\pretitle{\noindent\begin{minipage}{\textwidth} \raggedright\huge\bfseries\upshape\sffamily\boldmath
\color[rgb]{0,0,0.8}
}
\posttitle{\end{minipage} \vskip 0.6em}
\preauthor{\noindent \begin{minipage}{\textwidth} \raggedright\large\mdseries\sffamily}
\postauthor{
  \end{minipage} 
  \vskip 0.4em
  {
   \sffamily
   \color{black!80}
   \noindent \small
   \address
   \par 
   \authoremail
   }
   \par \vskip 0.4em
  }
\predate{ \noindent \hspace{-0.4em} \sffamily\small}
\postdate{\vskip 0.0em}

\usepackage{caption}
\DeclareCaptionFont{cfs}{\fontsize{8.5}{10.25}\selectfont}
\DeclareCaptionLabelSeparator{vline}{\;|\;}
\usepackage{tcolorbox}
\definecolor{abstractboxcolor}{cmyk}{0.1,0,0,0}
\newtcolorbox{abstractbox}{
  arc=0pt,
  boxrule=0pt,
  colback=abstractboxcolor,
  boxsep=0.5em,
  left=0pt, right=0pt, bottom=0pt, top=0pt,
  width=\columnwidth
}
\makeatletter
 \def\@textbottom{\vskip \z@ \@plus 1pt}
 \let\@texttop\relax
\makeatother
\renewenvironment{abstract}{
   \noindent
   \begin{minipage}{\textwidth}
   \upshape\sffamily \bfseries
   \fontsize{9}{11.5}\selectfont
  }{
   \end{minipage} 
   \vskip 2.0em
  }

\usepackage[numbers,sort&compress]{natbib}

\makeatletter \def\NAT@def@citea{\def\@citea{\NAT@separator\,}} \makeatother 
\usepackage{etoolbox}
\apptocmd{\sloppy}{\hbadness 10000\relax}{}{}

\hypersetup{
  bookmarks=true,
  colorlinks,
  linkcolor=blue,
  urlcolor=blue,
  citecolor=blue,
  plainpages=false,
  pdfpagelabels,
  final,
  breaklinks=true,
pdftitle={Bright chiral high harmonics in molecular enantiomers driven by focused vector beams}, 
pdfauthor={Nicola Mayer, Anne Weber, Daniele Toffoli, Margarita Khokhlova and Emilio Pisanty}
pdfkeywords={Chirality, Topology, Structured Light, High-Harmonic Generation}
}

\title{Bright chiral high harmonics in molecular enantiomers driven by focused vector beams}
\newcommand\shorttitle{Bright chiral high harmonics in molecular enantiomers driven by focused vector beams}

\author{
  Nicola~Mayer\,\orcidlink{0000-0002-8547-0073}\textsuperscript{1$\,*$},
  Anne~Weber\,\orcidlink{0000-0002-1651-5063}\textsuperscript{1},
  Daniele~Toffoli\,\orcidlink{0000-0002-8225-6119}\textsuperscript{2},
  Emilio~Pisanty\,\orcidlink{0000-0003-0598-8524}\textsuperscript{1}, Margarita~Khokhlova\,\orcidlink{0000-0002-5687-487X}\textsuperscript{1$\dagger$}}
  
\newcommand\shortauthor{N.\ Mayer et al.}

\newcommand\address{%
\textsuperscript{1} Attosecond Quantum Physics Laboratory, Physics Department, King's College London, Strand, London WC2R 2LS, UK\\
\textsuperscript{2} Dipartimento di Scienze Chimiche e Farmaceutiche, Università di Trieste, Via L. Giorgieri
1, 34127 Trieste, Italy}
\newcommand\authoremail{$^*$nicola.1.mayer@kcl.ac.uk $^{\dagger}$margarita.khokhlova@kcl.ac.uk}

\date{ \today }

\usepackage{textcomp}

\begin{document}

\twocolumn[
\begin{@twocolumnfalse}

\maketitle
\thispagestyle{firstpagestyle}

\begin{abstract}
\begin{abstract}
Synthetic chiral light (SCL) can drive highly enantiosensitive high-harmonic generation responses in randomly oriented chiral molecules through purely electric-dipole interactions. However, its experimental detection remains elusive, as the most enantiosensitive harmonics are typically orders of magnitude weaker than the achiral harmonic response. Here, we show that this limitation can be overcome by matching the chirality profile of the driving field to its intensity profile. To do so, we introduce globally chiral vector beams created by combining a tightly focused radially polarized beam at frequency $\omega$ with an azimuthally polarized beam at $2\omega$. The strong longitudinal component of the radially polarized beam makes the field locally chiral, and its chirality peaks close to the intensity maximum, yielding a beam with net global handedness. Performing strong-field simulations of high-harmonic generation in fenchone using \textit{ab-initio} molecular matrix elements, we find that the even harmonics are strongly enantiosensitive while remaining comparable in intensity to the neighbouring odd harmonics. This gives a large chiral dichroism of up to $\simeq57\%$ in the total harmonic yield, showing a favourable scaling of the chiral harmonic yield with respect to the focusing conditions compared to the existing literature. We additionally show that the enantiosensitivity is also encoded in the phase of the harmonics, leading to strong enantiosensitive spatial reshaping of the harmonic profile in the far-field. Furthermore, we demonstrate via a dynamical symmetry analysis that chiral and achiral channels can be disentagled via a Fourier analysis of the harmonic signal. These results bring the detection of SCL-driven chiral high-harmonic generation within experimental reach.
\end{abstract}
\end{abstract}

\vspace{-2mm}

\end{@twocolumnfalse}
]

\lettrine[lines=3, lhang=0.15]{S}{\:} 
ince the discovery of optical activity in tartrates by Pasteur in 1848 \cite{Gal:2008aa}, light has been used as a probe of molecular chirality. Chiroptical techniques have unlocked the study of this fundamental asymmetry in the microscopic world, revealing its prominent role in biological systems, like the homochirality of the naturally occurring amino acids and sugars \cite{Bonner:1995aa,Meinert:2011aa,Evans:2012aa}, as well as unlocking its technological potential, from chiral molecular devices \cite{Zhang:2005aa} to spintronics \cite{Naaman:2015aa}.

\begin{figure*}[t]
\centering
\includegraphics[width=18cm, keepaspectratio=true]{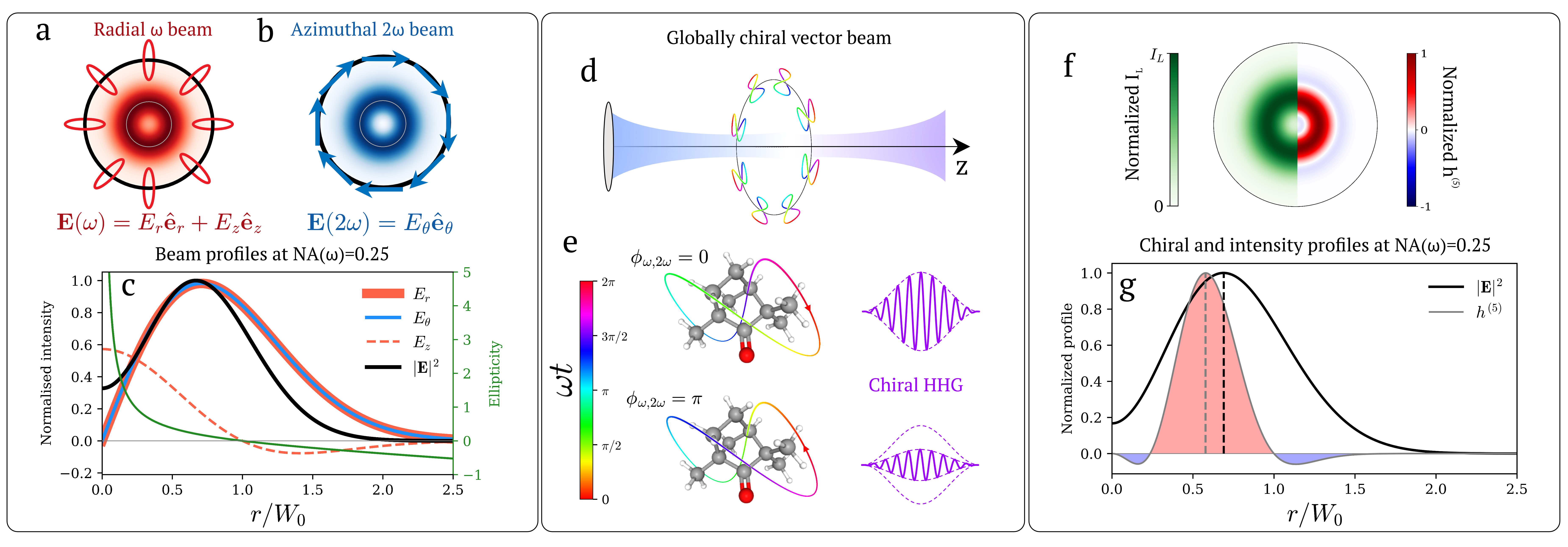}
\caption{\label{fig:Fig1} \textbf{(a)}: A radially polarized beam at $\omega$ frequency under tight-focusing develops a longitudinal component along the propagation axis. The resulting electric field is elliptically polarized in the plane defined locally by the radial and longitudinal direction. \textbf{(b)}: An azimuthally polarized beam at $2\omega$ frequency under tight-focusing does not develop a longitudinal component. \textbf{(c)}: Radial dependence of the longitudinal (dashed red line), radial (solid red line) and azimuthal (solid blue line) electric field profiles for the two-color field, together with the two-color intensity profile (solid black line) and forward ellipticity of the radially polarized beam (solid green line). Electric field profiles are normalized to the peak amplitude of the radial and azimuthal component and the intensity profiles is normalized to its peak maximum. \textbf{(d)}: The resulting two-color electric field near the focus displays synthetic chirality on the local scale, leading to chiral HHG in chiral molecules. \textbf{(e)}: The enantiosensitive interaction is controlled via the relative phase $\phi_{\omega,2\omega}$ between the two frequency components. \textbf{(f)}: Two-color intensity profile (left semicircle) and chiral correlation function $h^{(5)}$ (right semicircle) of the globally chiral vector beam. Both distributions are normalized to their peak maximum. Red (blue) $h^{(5)}$ indicates locally chiral light of opposite handedness. \textbf{(g)}: Radial profile of the chiral correlation function $h^{(5)}$. The radial distance corresponding to the maximum of $h^{(5)}$ is indicated by a vertical dashed grey line, while the radial distance corresponding to the maximum of the two-color intensity is indicated by a vertical dashed black line. The peak chirality is observed at $\simeq90\%$ of the two-color intensity. Red and blue shaded areas indicate the sign of $h^{(5)}$.}
\label{Fig1}
\end{figure*}

\begin{figure*}[t]
\centering
\includegraphics[width=16cm, keepaspectratio=true]{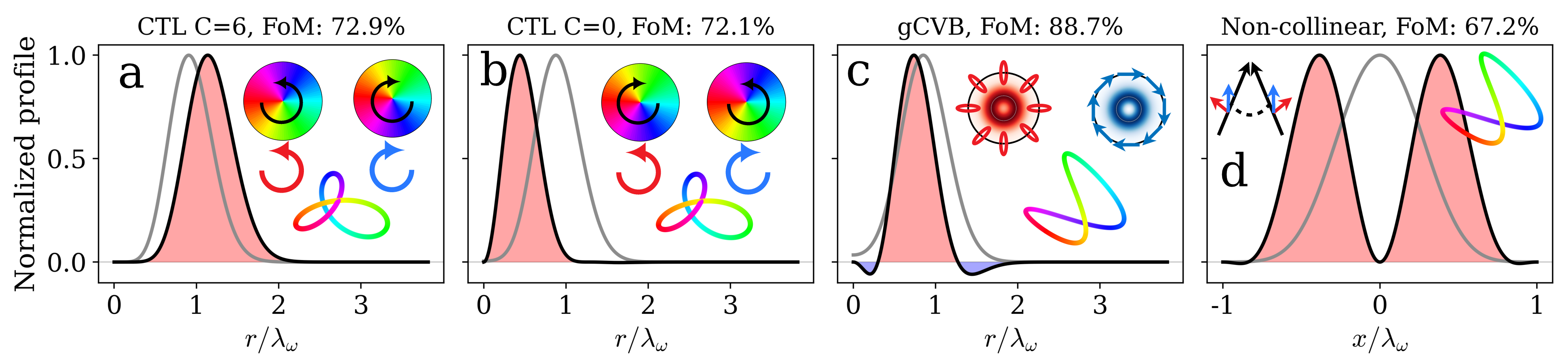}
\caption{Normalized chiral (black filled profiles) and intensity profiles (grey lines) of selected SCL beams with NA=0.25, where \textbf{(a)} corresponds to the CTL C=0 case\cite{Mayer:2025aa}, \textbf{(b)} to the CTL C=6 case \cite{Mayer:2024aa}, \textbf{(c)} to the gCVB case, and \textbf{(d)} to the non-collinear case \cite{Ayuso:2019aa}. The insets show schematically the $\omega-2\omega$ beams of each case, together with the corresponding chiral Lissajous curve.}
\label{Fig2}
\end{figure*}

\begin{figure*}[t]
\centering
\includegraphics[width=17cm, keepaspectratio=true]{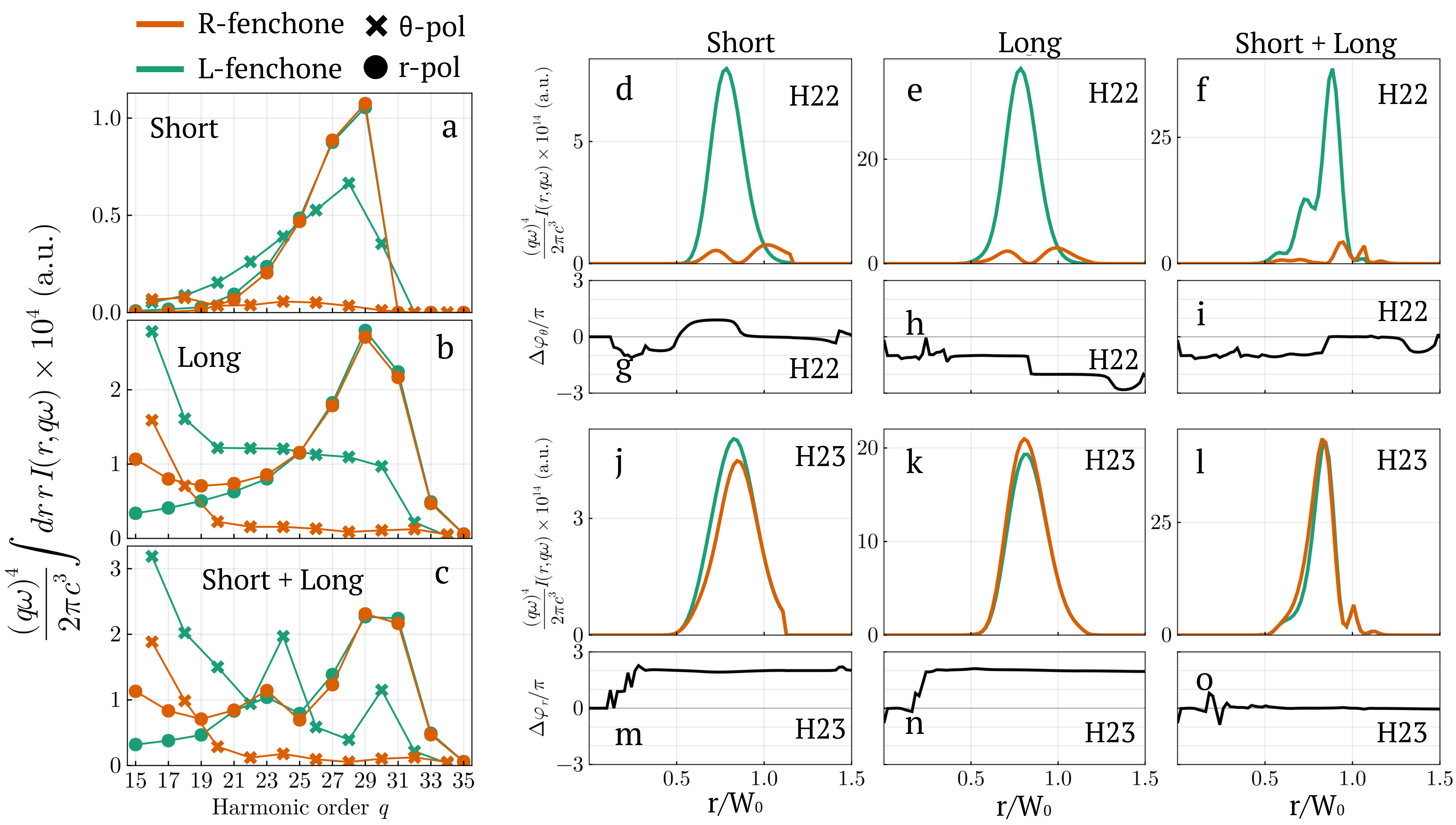}
\caption{\label{fig:Fig3}HHG spectrum in fenchone driven by globally chiral beams with $\omega=0.70$ eV ($1770$ nm), peak electric field amplitudes $F_{\omega}=0.018$ a.u. ($I_\omega\simeq11.3$ TW/cm$^2$), $F_{2\omega}=0.0018$ a.u. ($I_{2\omega}\simeq0.113$ TW/cm$^2$), and waist at focus $W_0\simeq1.27\cdot\lambda_\omega$ ($\text{NA}=\frac{\lambda_{\omega}}{\pi W_0}=0.25$). \textbf{(a)} HHG spectrum resulting from short trajectories, \textbf{(b)} long and \textbf{(c)} the coherent sum of both. Even harmonics are azimuthally polarized $\hat{\mathbf{e}}_\theta$ while odd harmonics are radially polarized $\hat{\mathbf{e}}_r$. \textbf{d-l)}: Radial intensity profiles of  the even H22 (d-f) and odd H22 (j-l), resulting from short (d,j) and long (e,k) trajectories, and the coherent sum of both (f,l). \textbf\textbf{(g-o)}: Radial phase profiles of the radial component of H22 (g-i) and of the azimuthal component of H23 (m-o), where $\Delta\varphi=\varphi_{\mathrm{R}}-\varphi_{\mathrm{L}}$ is the phase difference between the two enantiomers, resulting from short (g,m) and long (h,n) trajectories, and the coherent sum of both (i,o).}
\label{Fig3}
\end{figure*}

\begin{figure}[tb]
\centering
\includegraphics[width=8.5cm, keepaspectratio=true]{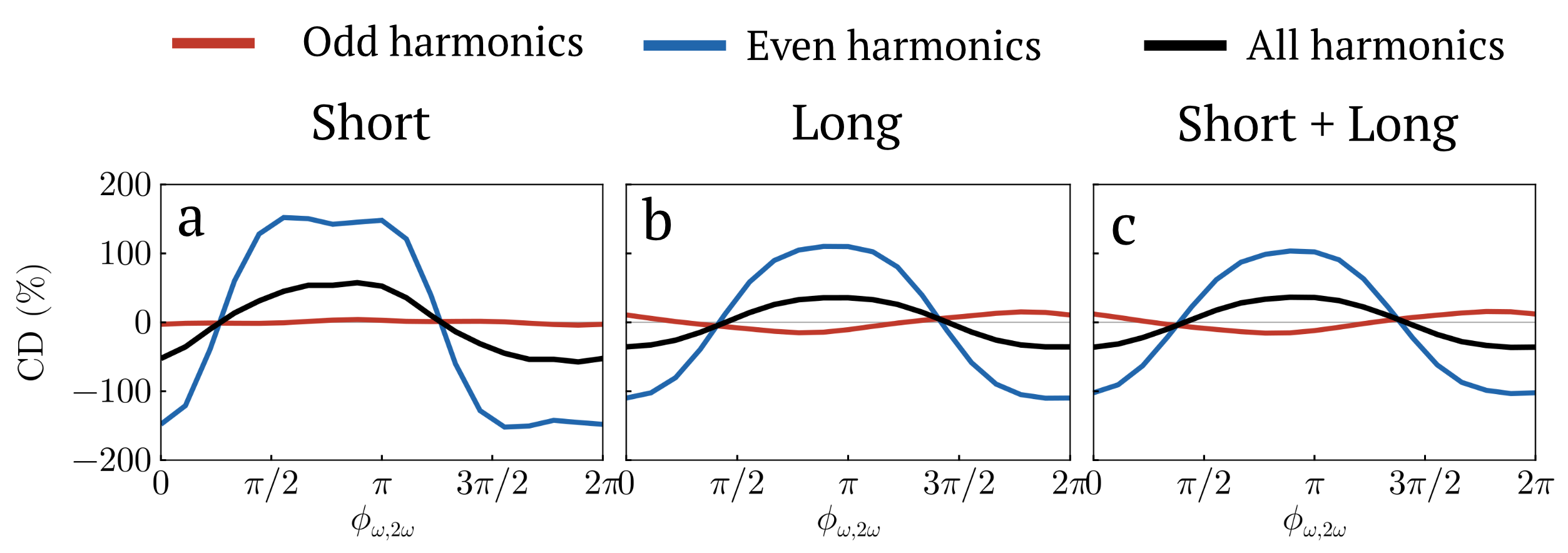}
\caption{\label{fig:Fig4} Chiral dichroism in harmonic yield $\text{CD}=2(Y_R-Y_L)/(Y_R+Y_L)$ in percent integrated over the frequency range of the spectrum of Figs. \ref{Fig3}a,b,c. The contribution of \textbf{(a)} short and \textbf{(b)} long trajectories and \textbf{(c)} their total coherent sum for gCVB, as well as the total yield of even, odd and all harmonics. }
\label{Fig4}
\end{figure}

\begin{figure*}[t]
\centering
\includegraphics[width=17cm, keepaspectratio=true]{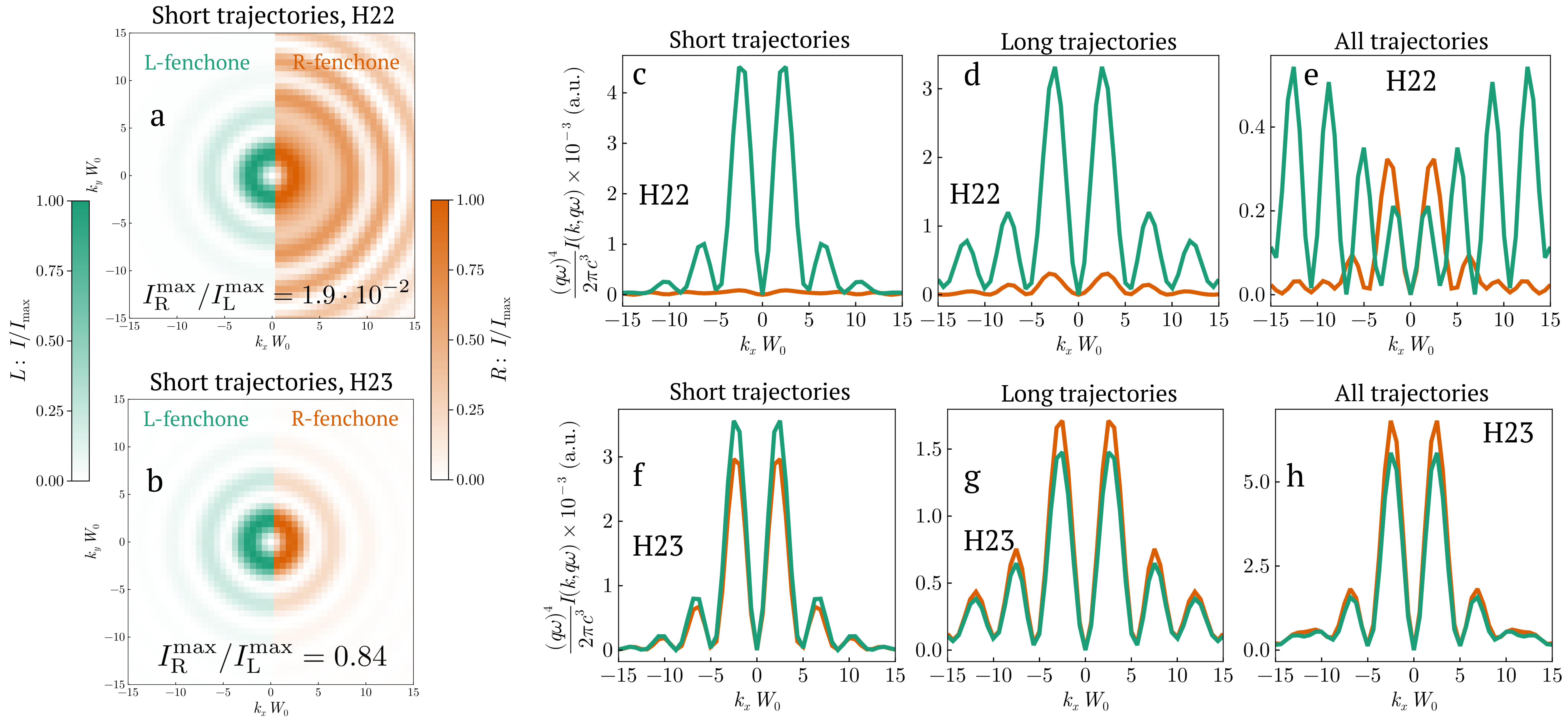}
\caption{\label{fig:Fig5}Far-field spatial profiles of the HHG response in the enantiomers, where green and orange colors correspond to L- and R-fenchone respectively. \textbf{(a)}: Far-field spatially resolved profile of H22 for L- (green colorscale) and R-fenchone (orange colorscale). \textbf{(b):} Same as (a) for harmonic 23. In both panels we normalize the profiles for each harmonic and enantiomer to aid visualization of the feature, and retain only the contributions of the short trajectories. \textbf{(c,d,e)}: Radially resolved harmonic profiles of H22 retaining the contributions of (c) short and (d) long trajectories, and (e) their coherent sum. \textbf{(f,g,h)}: same as (c,d,e) for H23. All results are obtained from the corresponding near-field profiles of Fig. \ref{Fig3}.}
\label{Fig5}
\end{figure*}

\begin{figure*}[t]
\centering
\includegraphics[width=17cm, keepaspectratio=true]{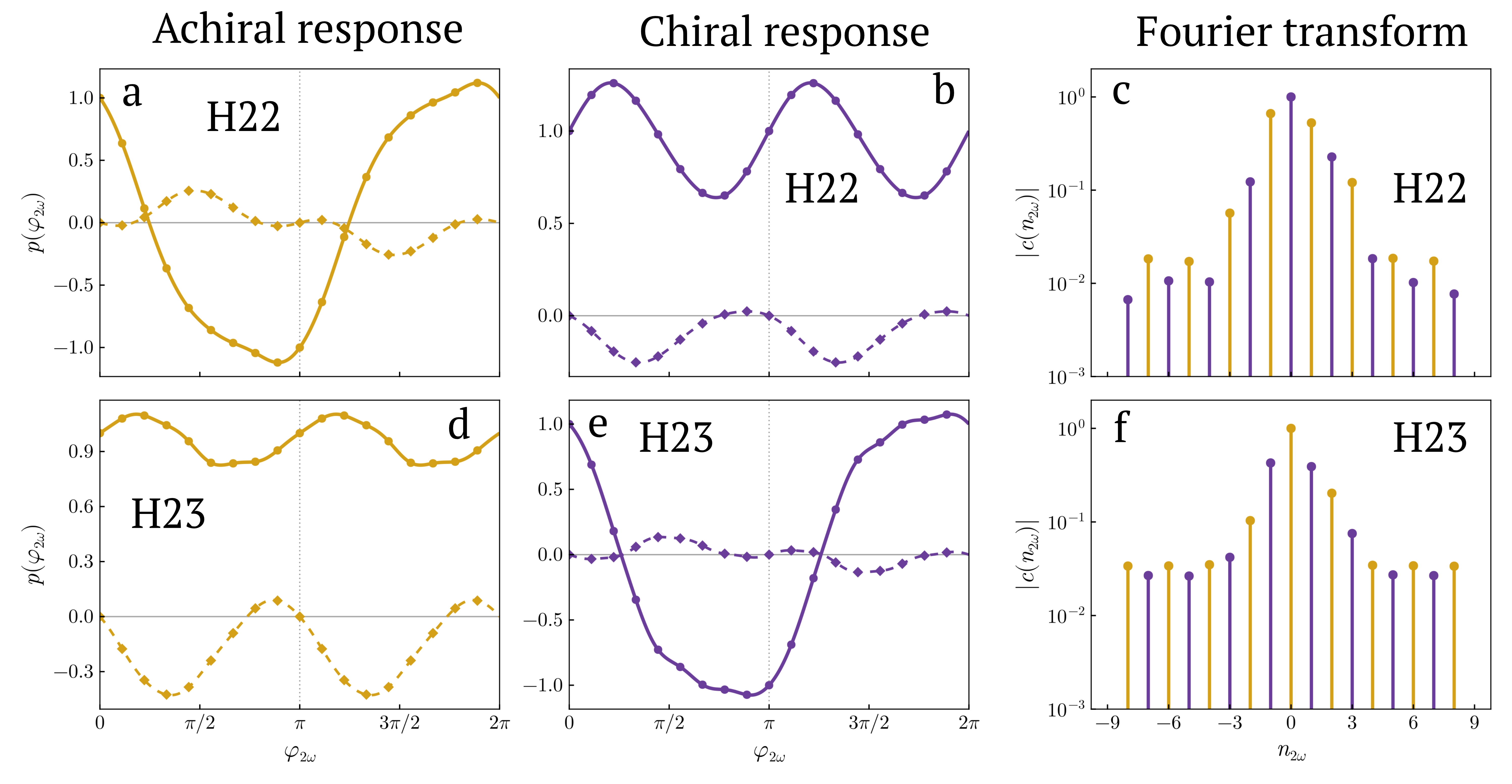}
\caption{\label{fig:Fig6} Isolation of chiral and achiral components for even (H22) and odd (H23) harmonic orders via Fourier transform. The analysis is performed taking into account only the short trajectories contributions in the far-field. \textbf{(a,d):} Achiral response dependence with respect to the $2\omega$ phase $\phi_{2\omega}$ for H22 (a) and H23 (b). \textbf{(b,e):} Chiral response dependence with respect to $\phi_{2\omega}$ for H22 (b) and H23 (e). In (a,b,d,e) the solid dotted lines correspond to the real part of the response, while the dashed dotted lines correspond to the imaginary part. \textbf{(c,f):} Fourier transform spectrum of the achiral (gold lines) and chiral (purple lines) responses with respect to the $\phi_{2\omega}$ phase. Chiral and achiral response correspond to even and odd $n_{2\omega}$ for even harmonics, while for odd harmonics the opposite is true, following the dynamical symmetries of the field.}
\end{figure*}

While well established, workhorse chiroptical techniques such as circular dichroism (CD) or optical rotation (OR) \cite{Schellman:1975aa} are fundamentally limited by their reliance on weak magnetic dipole interactions, resulting in chiral signals on the order of few tenths of percent that can be observed only in dense samples. In recent decades, this has spurred the development of novel chiroptical techniques capable of bypassing this limitation. These efforts have followed two main directions: enhancing conventional CD or OR signals, e.g. using superchiral fields \cite{Tang:2010aa} and plasmonic nanostructures \cite{Collins:2017aa}, or developing novel chiroptical techniques relying purely on electric-dipole interactions \cite{Smirnova:2025aa,Ayuso:2022aa}. Among this family of techniques we find e.g. photoelectron circular dichroism \cite{Janssen:2014aa} (PECD), where chiral signals can reach $\simeq10\%$ of the total photoelectron signal, or microwave enantiosensitive population transfer \cite{Eibenberger:2017aa,Patterson:2013aa}, where highly efficient enantiosensitive population transfer between rotational states of a chiral molecule can be achieved. More recently, Ayuso \textit{et al.} introduced the concept of synthetic chiral light (SCL) in the optical domain \cite{Ayuso:2019aa}, which combines the high sensitivity of electric-dipole techniques with the exquisite temporal resolution provided by ultrafast and attosecond spectroscopy \cite{Villeneuve:2018aa}. SCL is obtained by mixing multiple optical wavelengths spanning three orthogonal directions, resulting in a temporal chiral Lissajous curve drawn by the polarization vector over one optical cycle. Theory has shown \cite{Ayuso:2019aa} that in randomly oriented chiral molecular ensembles, SCL can drive extremely strong enantiosensitive responses reaching the theoretical maximum of 200\% chiral dichroism, both at the perturbative level like in sum-frequency generation (SFG) \cite{Vogwell:2023aa,Rego:2023aa,Lohr:2026aa,Rodriguez:2026aa} as well as at the non-perturbative one like in high-harmonic generation (HHG)  \cite{Ayuso:2019aa,Ayuso:2021aa,Neufeld:2019aa}. Since the handedness of the SCL field depends on the relative phase between the different wavelengths, the spatial distribution of the handedness of light can be engineered as well, giving rise to one-dimensional chiral light gratings with controllable handedness that can diffract and redirect in an enantiosensitive fashion both HHG \cite{Ayuso:2021aa} as well as free-induction decay \cite{Khokhlova:2022aa} radiation. Choosing judiciously the experimental geometry, globally chiral beams with same handedness over the interaction region can also be created \cite{Ayuso:2019aa,Rego:2023aa}, leading to net enantiosensitive differences in total yield of selected harmonic orders. In two dimensions, the combination of SCL with vortex beams in a tightly focused collinear geometry has led to the discovery of chiral topological light (CTL), which is built by SCL beams with an azimuthally varying handedness described by an integer topological charge \cite{Mayer:2024aa}, where the high enantiosensitivity of SCL combined with the inherent topological robustness of vortex beams leads to robust detection of chiral signals in enantiomeric mixtures. In the few-photon regime, recent experimental efforts have now confirmed the validity of SCL and CTL as powerful new chiroptical tools \cite{Greenwood:2026aa,Li:2026aa}. 

However, in the strong field regime where SCL drives enantiosensitive HHG radiation \cite{Ayuso:2019aa,Ayuso:2021aa,Mayer:2024aa}, the experimental detection remains elusive. For example, in the non-collinear case of Ref. \cite{Ayuso:2019aa} two beams, each carrying orthogonally polarized $\omega$ and $2\omega$, components were crossed at an opening angle of $\alpha=10^{\circ}$, resulting in a HHG spectrum that displays highly enantiosensitive even $2q\omega$ harmonic orders ($q\in\mathbb{N}$) that are strongly suppressed in magnitude compared to the neighboring achiral odd $(2q+1)\omega$ orders. Similarly, in the tightly-focused case of Ref. \cite{Mayer:2024aa},where two vortex beams with counter-rotating SAM and OAM were crossed to create CTL, the topological enantiosensitive rotation of the spatial profile of HHG radiation can be clearly observed at $3q\omega$ harmonic orders, but these are much weaker than the dominant $(3q+1)\omega$ and $(3q+2)\omega$ doublets, where the response is masked by the achiral contributions. In this theory work, we show that these limitations can be overcome by using vector beams, creating SCL that leads to strongly enantiosensitive signals on the same order of magnitude of the achiral response, bringing the detection of SCL effects in strong-fields within experimental reach.

To create SCL that drives bright chiral HHG harmonics, i.e. harmonics that are both highly enantiosensitive and comparable in magnitude to the achiral response of the molecular ensemble, two conditions must be met. First, the Lissajous curve drawn by the electric field must be chiral on the local scale of the molecule. This requires the field to span all three spatial dimensions. In a collinear geometry, the third dimension can only come from the longitudinal component that the beam develops under tight focusing \cite{Bliokh:2015aa,Ayuso:2021ab}. Hence, we need to choose a beam whose longitudinal component is as strong as possible. Second, the regions where the field is most chiral must coincide with those where it is most intense. Since HHG depends nonlinearly on the local field intensity due to the tunneling step of the strong-field process \cite{Lewenstein:1994aa},  regions of high chirality but low intensity will contribute little to the harmonic emission, while regions of high intensity but low chirality will produce a strong achiral background that masks the enantiosensitive response. The spatial profile of the field chirality should thus match the intensity profile of the beam as closely as possible.

Cylindrical vector beams satisfy both conditions naturally. In particular, within the broader family of structured light beams \cite{Forbes:2021aa}, radially polarized beams are known to develop a strong longitudinal component under tight focusing \cite{Dorn:2003aa}, a property exploited e.g.\ for sub-diffraction focusing \cite{Yu:2016aa} and particle acceleration \cite{Powell:2024aa}. We therefore choose a radially polarized beam at the fundamental frequency $\omega$. Near the focus, its radial and longitudinal components oscillate $\pi/2$ out of phase, so the field is elliptically polarized in the local $(\hat{\mathbf{e}}_r,\hat{\mathbf{e}}_z)$ plane, where $\hat{\mathbf{e}}_{\mathrm{r}/\theta}$ are the unit vectors in the radial and azimuthal directions (Fig.~\ref{Fig1}a). To complete the chiral Lissajous curve, we add an azimuthally polarized beam at $2\omega$. Under tight focusing, this beam does not develop a longitudinal component and remains linearly polarized along $\hat{\mathbf{e}}_\theta$, orthogonal to the plane of the $\omega$ ellipse (Fig.~\ref{Fig1}b). Locally, the resulting field is the same type of SCL as in the non-collinear configuration of Ref.~\cite{Ayuso:2019aa}, where an elliptically polarized $\omega$ field is combined with a $2\omega$ field linearly polarized orthogonal to its plane. Here, however, it is realized in a collinear, cylindrically symmetric geometry. Moreover, both beams share the same doughnut-shaped transverse profile, so the field is most chiral close to where it is most intense, as we quantify below. Assuming equal waist at the focus for both beams, the total electric field at the focus $z=0$ (see Methods for a general definition of vector-vortex fields) is given by
\begin{align}
    \mathbf{E}(\mathbf{r},t)&=\mathrm{Re}\left[\mathbf{E}_{\mathrm{RP}}(\mathbf{r})e^{-\text{i}\omega t}+\mathcal{R}\mathbf{E}_{\mathrm{AP}}(\mathbf{r})e^{-\text{i}(2\omega t+\phi_{2\omega})}\right],
\end{align}
where 
\begin{align}
    \mathbf{E}_{\mathrm{RP}}(\mathbf{r})&=\frac{2\mathcal{C}\mathcal{E}_0}{\sqrt{\pi}W^2_0}e^{-\frac{r^2}{W^2_0}}\left[r\hat{\mathbf{e}}_r+\frac{2\text{i}(W^2_0-r^2)}{kW^2_0}\hat{\mathbf{e}}_z\right],\\
    \mathbf{E}_{\mathrm{AP}}(\mathbf{r})&=\frac{2\mathcal{C}\mathcal{E}_0}{\sqrt{\pi}W^2_0}e^{-\frac{r^2}{W^2_0}}r\hat{\mathbf{e}}_\theta,
\end{align}
where $W_0$ is the waist at focus, which we fix to be the same for both frequencies, $\mathcal{E}_0$ is the electric field strength, $r=\sqrt{x^2+y^2}$, $\mathcal{C}=W_0\sqrt{e\pi/2}$ is a normalization constant ensuring that the peak maximum of the electric field at $z=0$ corresponds to $\mathcal{E}_0$, $\mathcal{R}$ is the ratio of the peak field amplitude of the azimuthally polarized $2\omega$ beam to that of the radially polarized $\omega$ beam and  $\hat{\mathbf{e}}_r$ and $\hat{\mathbf{e}}_\theta$ are the radial and azimuthal unit vectors respectively. The profiles of the radial, azimuthal and longitudinal components of the two-color fields are shown in Fig. \ref{fig:Fig1}c for beam waist at the focus of $W_0\simeq1.27 \lambda_\omega$, corresponding to a numerical aperture for the $\omega$ beam of $\text{NA}=\lambda_\omega/(\pi W_0)=0.25$ and for the $2\omega$ beam of $\text{NA}=0.125$. The transverse ellipticity $\epsilon=E_z/E_r$ of the radially polarized beam in the $(\hat{\mathbf{e}}_r,\hat{\mathbf{e}}_z)$ plane is shown in green: at the center of the beam $(r=0)$ the field is purely longitudinally polarized, while at $r=W_0$ the field is purely radially polarized, with the transverse ellipticity switching sign before and after the node. 

To characterize the spatial distribution of the local chirality of this beam, we use the chiral correlation function \cite{Ayuso:2019aa} $h^{(5)}=\mathbf{E}^*(2\omega)\cdot\left[\mathbf{E}^*(\omega)\times\mathbf{E}(\omega)\right]\mathbf{E}(\omega)\cdot\mathbf{E}(\omega)$, where $\mathbf{E}(r\omega)$ are the complex vector amplitudes of the electric field at the given frequency. It is then easy to see that for the vector beams considered here, the chiral correlation function has a purely radial dependence and is given analytically in terms of the scaled radial coordinate $\rho=r/W_0$ by
\begin{align}
    h^{(5)}(\rho)=&\text{i}\mathcal{R}\mathcal{E}^5_0(2e)^{5/2} e^{-5\rho^2}\rho^2(1-\rho^2)\\
    &\times\frac{4(1-\rho^2)^2-\rho^2\Phi^2}{\Phi^3},
\end{align}
where $\Phi=k_\omega W_0=2\pi W_0/\lambda_\omega=2/\text{NA}$ and $\text{NA}$ is the numerical aperture of the $\omega$ beam ($\Phi=8$). At a given radial distance $\rho$, the beam displays a ring along the azimuthal coordinate $\theta$ of chiral Lissajous curves of the same handedness, as shown schematically in Fig. \ref{Fig1}d, which will interact enantiosensitively with a chiral molecule depending on the relative phase between the two frequencies (Fig. \ref{Fig1}e), giving rise to chiral HHG emission. The chiral correlation function $h^{(5)}(\rho)$ and the total intensity profile of the two-color field $|\mathbf{E}(\mathbf{r})|^2$ are shown in Fig. \ref{Fig1}f,g. $h^{(5)}(\rho)$ has a node at $\rho=1$, corresponding to the zero of the transverse ellipticity of the radially polarized beam at $r=W_0$. While for $\rho>1$ ($r>W_0$) and $\rho<1$ ($r<W_0$) the chiral correlation function has opposite sign, corresponding to local SCL of opposite handedness, the magnitude $h^{(5)}(\rho)$ clearly contains an unequal amount of light-field enantiomers, leading to a net global chirality of the beam once the chirality is spatially averaged, i.e. $\int_0^{\infty}d\rho\,\rho \,h^{(5)}(\rho)\neq0$. We therefore name the field considered here a \textit{globally chiral vector beam} (gCVB).

As mentioned earlier, owing to the non-perturbative nature of the HHG process, to maximize the magnitude of the enantiosensitive signals the chiral and intensity profiles of SCL beams should be as aligned as possible. To compare this alignment in gCVB to previous SCL beams considered in the literature, we propose the figure of merit (FoM) for a given beam $\mathbf{E}$,
\begin{align}
    \label{eq:FoM}
    \text{FoM}[\mathbf{E}]&=\frac{\int_{\Omega\in\mathbb{R}^3}d\mathbf{r}|h^{(5)}(\mathbf{r})|\left(I_L(\mathbf{r})/I^{\mathrm{max}}_L\right)}{\int_{\Omega\in\mathbb{R}^3}d\mathbf{r}|h^{(5)}(\mathbf{r})|},
\end{align}
which we obtain by integrating the chirality profile of the beam described by $|h^{(5)}(\mathbf{r})|$ against its normalized intensity profile $I_L(\mathbf{r})/I^{\mathrm{max}}_L$ over the region of interest $\Omega\in\mathbb{R}^3$, where $I^{\mathrm{max}}_L$ is the peak intensity over $\Omega$. 

We consider three relevant cases from the literature where SCL was synthetized from $\omega-2\omega$ beams for chiral HHG: (i) CTL with a topological charge of $C=6$ as in Ref. \cite{Mayer:2024aa}, obtained by combining two equally intense circularly polarized beams with spin angular momentum $\sigma_\omega=-\sigma_{2\omega}=1$ and orbital angular momentum $\ell_\omega=-\ell_{2\omega}=1$, (ii) CTL with a topological charge of $C=0$ as in Ref. \cite{Mayer:2025aa} (equally intense $\omega-2\omega$ with $\sigma_\omega=-\sigma_{2\omega}=1$, $\ell_{\omega}=-\ell_{2\omega}=-1$), and (iii) non-collinear globally chiral SCL obtained by crossing two beams at an opening angle $2\alpha$ as in Ref. \cite{Ayuso:2019aa}, where each beam carries the two frequencies with orthogonal linear polarization and $I_{2\omega}/I_{\omega}=0.01$. Since the local Lissajous curve of the gCVB beam here is of the same type of case (iii), we set $\mathcal{R}=0.1$ for the gCVB beam as well. For gCVB and cases (i,ii), which employ collinear geometries, we consider a numerical aperture $\text{NA}=\lambda_\omega/(\pi W_0)=0.25$, while for the non-collinear beam of case (iii) we consider the opening angle $\alpha=14.48^{\circ}$ between the two beams to match the numerical aperture $\text{NA}=\sin\alpha=0.25$. For all fields we consider a fundamental wavelength of $\lambda_\omega=1770$ nm, as in Ref. \cite{Ayuso:2019aa}. For the gCVB and (i,ii), the FoM is integrated over the positive radial cut $\rho=[0,\infty)$, while for the beam (iii), where globally chiral SCL is created within a periodic intensity grating, the spatial region corresponds to a single period of the grating $\Omega=\{x\in[-\lambda_\omega/(4\sin\alpha),\lambda_\omega/(4\sin\alpha)]\}$. We refer the reader to the SI \cite{SuppNotes} for additional results on the FoM.

Fig. \ref{Fig2} shows the normalized chiral and intensity profiles for the beams, together with their corresponding FoM. The gCVB beam is clearly the best scoring configuration (see the Supplementary Material for additional results on the FoM over a wider range of parameters). This results from both the local and global aspects of gCVB's chirality: on the one hand, the Lissajous curves of the type created by gCVB (or Ref. \cite{Ayuso:2019aa}) are simply more chiral as measured by $h^{(5)}$ compared to the trefoil curve arising in the bicircular $\omega-2\omega$ fields of Refs. \cite{Mayer:2024aa,Mayer:2025aa} (see also the SI \cite{SuppNotes}). On the other hand, when compared to the non-collinear arrangement of Ref. \cite{Ayuso:2019aa}, gCVB presents a better alignment of the chirality and intensity profiles of the beam, clearly visible in Fig. \ref{Fig1}g where the peak maximum of $h^{(5)}$ sits at $\simeq90\%$ of the peak maximum of the intensity profile (indicated by vertical dashed grey and black lines respectively), in contrast to the non-collinear case where the peak chirality sits at $\simeq70\%$ of the peak maximum of the intensity profile. For additional results on the FoM over a wider range of parameters, see the SI (\cite{SuppNotes}). 

We now examine how the alignment of the chiral and intensity profiles in gCVB leads to an enhancement in the net magnitude of the enantiosensitive signals compared to the achiral response. To do so, we perform numerical simulations of chiral HHG driven by gCVB in a randomly oriented ensemble of fenchone molecules, a chiral molecule widely studied in the previous SCL literature \cite{Ayuso:2021aa,Mayer:2024aa}. The semi-analytical DFT-based numerical approach \cite{Ayuso:2019aa,Mayer:2024aa,Ayuso:2021aa,Ayuso:2018aa} is described in detail in the Methods section. We use a fundamental wavelength of $\lambda_\omega=1770$ nm as in Ref. \cite{Ayuso:2019aa}, peak electric field amplitude $E_{\omega}=0.018$ a.u. ($I_\omega\simeq11.3$ TW/cm$^2$), $\mathcal{R}=0.1$ ($I_{2\omega}\simeq0.113$ TW/cm$^2$), and equal waist at focus for the two beams of $W_0\simeq1.27\lambda_\omega$ ($\text{NA}=\lambda_\omega/(\pi W_0)=0.25$). The response of the molecular ensemble in the near-field is shown in Fig. \ref{Fig3}, where we report the power spectrum of the harmonic dipole $P(r,\omega)=(q\omega)^4/(2\pi c^3)I(r,q\omega)$, where $c$ is the speed of light and $I(r,q\omega)=|\mathbf{d}(r,q\omega)|^2$ and $\mathbf{d}(r,q\omega)$ is the harmonic dipole. One can see in Figs. \ref{Fig3}a,b,c the spatially averaged HHG power spectrum in the plateau region from harmonic 15 ($I_p/\omega\simeq13$, $I_p=0.316$ a.u.) to harmonic 35, where the harmonic cutoff is at $\omega_q/\omega\simeq30$, and $I(q\omega)=(q\omega)^4/(2\pi c^3)|\mathbf{d}(q\omega)|^2$, where we retain, following the literature, only the in-plane radial and azimuthal components of the harmonic dipole $\mathbf{d}(q\omega)=(d_r(q\omega),d_\theta(q\omega))$. Despite the polychromatic nature of the field, the electron dynamics is dominated by the intense radial component of the fundamental $\omega$ field, resulting in an HHG spectrum where the contribution of short and long trajectories can be clearly separated \cite{Weber:2026aa,Weber:2026ab,Zou:2026aa}. Fig. \ref{Fig3}a and b correspond to the harmonic spectrum retaining only the short and long trajectories contribution respectively, while panel c shows the spectrum obtained by adding coherently the two contributions. The harmonic yield resulting from the short trajectories increases along the plateau up to the harmonic cutoff, whereas the long trajectories contribution is mostly constant over the plateau region. This is in agreement with monochromatic linearly polarized fields \cite{Pisanty:2020aa}, confirming that it is the radially polarized component of the fundamental beam that dominates the electronic dynamics. 

While odd harmonics retain the polarization of the fundamental field (where the dots in Figs. \ref{Fig3}a,b,c indicate radial polarization of the harmonics), the even harmonics follow the second harmonic polarization and are azimuthally polarized (black crosses). This is a result of the dynamical symmetry of the field \cite{Alon:1998aa}, where at a given spatial point $\mathbf{r}$ a half-period temporal shift $t\rightarrow t+T/2=t+\pi/\omega$ together with a rotation of an angle $\pi$ around the polarization axis $\hat{\mathbf{e}}_\theta$ of the second harmonic leaves the field unchanged, i.e.
\begin{align}
    \label{eq:dynsym}
    \mathbf{E}(\mathbf{r},t+T/2)=R_{\hat{\mathbf{e}}_\theta}(\pi)\mathbf{E}(\mathbf{r},t).
\end{align}
Since the molecules are randomly oriented, the medium is isotropic and thus the harmonic dipole inherits this symmetry $\mathbf{d}(t+T/2)=R_{\hat{\mathbf{e}}_\theta}(\pi)\mathbf{d}(t)$. Expanding the dipole in the harmonic components $\mathbf{d}(t)=\sum_q \mathbf{f}_q\exp(\text{i}q\omega t+\phi_q)$, the dynamical symmetry imposes that $(-1)^q\mathbf{f}_q=R_{\hat{\mathbf{e}}_\theta}(\pi)\mathbf{f}_q$. Hence, if $q$ is odd, its azimuthal component must be $f_{q,\theta}=0$ and the harmonic is polarized in the $(r,z)$ plane; conversely, if $q$ is even then $f_{q,r}=f_{q,z}=0$ and the harmonic is polarized along the azimuthal direction $\hat{\mathbf{e}}_\theta$.

At the same time, since the molecules are chiral and related by mirror symmetry, which we can represent via an improper rotation operator $\hat{\sigma}$, the harmonic dipoles of the left- and right-handed enantiomers obey \cite{Tzur:2022aa,Lerner:2023aa,Neufeld:2026aa}
\begin{align}
    \label{eq:chirsym}
    \mathbf{d}_{R}[\mathbf{E}]=\hat{\sigma}\mathbf{d}_L[\hat{\sigma}\mathbf{E}].
\end{align}
In other words, the response of the right-handed molecule to a chiral field $\mathbf{E}$ can be obtained by reflecting on a mirror the response of a left-handed molecule to the mirror field $\sigma\mathbf{E}$. This relation holds for both even and odd harmonic orders, and hence, nothing in principle prohibits the harmonic spectrum to be enantiosensitive at all harmonic orders.

Indeed, when comparing the HHG spectrum of L- (green lines) and R-fenchone (orange lines), enantiosensitivity in harmonic yield is observed at both odd (radial) and even (azimuthal) harmonic orders. In particular, strong differences in the yield of even harmonics for the two enantiomers are seen across the harmonic spectrum, confirming their nature as highly sensitive probes of molecular chirality in SCL-driven HHG \cite{Ayuso:2019aa}. Notably, odd harmonics also show clear enantiosensitivity, although weaker than the even harmonics and mostly in the lower part of the harmonic spectrum.

The different enatiosensitivity of the even and odd harmonics can be understood in terms of the multiphoton pathways contributing to the achiral and chiral response. In a randomly oriented ensemble, pathways involving an odd total number of photons from the two drivers contribute to the achiral response, while those involving an even number contribute to the chiral response. Since the $2\omega$ field is weak compared with the $\omega$ field, the dominant pathways are those that use at most one $2\omega$ photon. For an even harmonic of energy $2\text{N}\omega$, the achiral response therefore requires the absorption of $2\text{N}-2$ photons at $\omega$ and one photon at $2\omega$, whereas the chiral response can be reached with $2\text{N}$ photons at $\omega$ alone. For an odd harmonic of energy $(2\text{N}+1)\omega$, the roles are reversed: the achiral response requires $2\text{N}+1$ photons at $\omega$, while the chiral response requires $2\text{N}-1$ photons at $\omega$ and one at $2\omega$. For even harmonics, the weak $2\omega$ field thus suppresses the achiral channel, bringing it to the same order of magnitude as the chiral one and leading to a large chiral dichroism. For odd harmonics, it is instead the chiral channel that is suppressed, so the dichroism scales with the small ratio of the chiral to the achiral amplitude. In addition, as the kinetic energy of the returning electron increases, its continuum wavefunction is less distorted by the chiral molecular potential and approaches a plane wave. This reduces the enantiosensitivity of the odd harmonics towards the high-energy end of the plateau, similarly to the decrease of photoelectron circular dichroism at high photoelectron energies \cite{Nahon:2016aa}.

Fig. \ref{Fig4} shows the chiral dichroism in total harmonic yield across the harmonic spectrum of panels (a-c) in Fig. \ref{Fig3} as a function of the relative phase between the two colors $\phi_{\omega,2\omega}$. The phase is changed by keeping $\phi_\omega=0$ while varying $\phi_{2\omega}$ between 0 and $\pi$, i.e. between opposite light enantiomers. The normalized integrated yield is obtained as $\text{CD}=2(Y_R-Y_L)/(Y_R+Y_L)$, where $Y_{R/L}$ are the harmonic yield for the right- and left-enantiomers, obtained as $Y_{R/L}=\sum_q P(q\omega)$, where $P(q\omega)$ is the radially integrated power spectrum of the harmonic dipole and $\text{CD}(\phi)=-\mathrm{CD}(\phi+\pi)$. For short trajectories, the integrated harmonic yield for odd harmonics reaches at best $\simeq4\%$, while for even harmonics the maximum enantiosensitive yield is $\simeq150\%$. For long trajectories, the maximum $\text{CD}$ for odd harmonics is $\simeq15\%$, while for even harmonics it is $\simeq110\%$. In particular, since the net harmonic yield of the even harmonics is comparable to the odd ones, the total harmonic yield integrated over both even and odd orders reaches $\simeq57\%$ for short trajectories and $\simeq35\%$ for long ones.

To get further insight into the HHG response, we focus on a pair of neighboring even and odd harmonics, H22 and H23. In panels (d-o) of Fig. \ref{Fig3} we show the radially resolved intensity profiles of these harmonics for the two enantiomers, as well as the relative phase between the two enantiomers of their azimuthal (for H22) and radial (for H23) components. Notably, while the local intensity of the harmonic yield differs between right and left enantiomers for both harmonics -- with H22 showing almost complete suppression of the response in R-fenchone -- the even harmonic order emission is in anti-phase between the two enantiomers on the leading edge of the intensity profile from the center of the beam ($\Delta\varphi_{\theta}=\varphi_\theta^R-\varphi_\theta^L\simeq\pi$). Thus, while differences in harmonic yield are observed in both even and odd harmonics, the strong enantiosensitive phase dependence of the even harmonics will also lead to a strong spectral reshaping of the harmonic lines in the far-field. Analogous conclusions can be taken for other pairs of harmonic even and odd harmonics across the spectrum.

Fig. \ref{Fig5} shows the far-field, spatially resolved profile of H22 and H23. Enantiosensitive yields for both harmonics are observed; yet, as expected from the phase dependence of the harmonics shown in Fig. \ref{Fig3}, the enantiosensitivity for the odd harmonic is purely encoded in the intensity modulation, but not in its lineshape. On the contrary, the strongly enantiosensitive phase profile of the even harmonic maps onto large differences not only in yield, but in far-field spatial profile. Note that, barring propagation effects (which we do not take into account here by working in the thin gas jet approximation), the total harmonic power is conserved during propagation: thus, the chiral dichroism in harmonic yield shown in Fig. \ref{Fig4} is preserved going to the far-field (not shown here).

Finally, the chiral sensitivity of gCVB-driven chiral HHG can be further pushed by performing a Fourier analysis of the harmonic signal dependence on the phase of the second harmonic $\phi_{2\omega}$. In particular, we notice that a phase shift $\phi_{2\omega}\rightarrow\phi_{2\omega}+\pi$ is equivalent to a reflection of the field in the plane of the fundamental, i.e. $\mathbf{E}_{\phi_{2\omega}+\pi}(t)=\sigma_{\hat{\mathbf{e}}_\theta}\mathbf{E}_{\phi_{2\omega}}(t)$, where we defined the reflection operator $\sigma_{\hat{\mathbf{e}}_\theta}:\,(f_r,f_\theta,f_z)\rightarrow(f_r,-f_\theta,f_z)$. The harmonic dipole will then inherit the same property, so that
\begin{align}
\label{eq:mirsym}
\mathbf{f}_q^R[\phi_{2\omega}+\pi]=\sigma_{\hat{\mathbf{e}}_\theta}\mathbf{f}^L_q[\phi_{2\omega}],
\end{align}
that is, the phase shift maps the harmonic dipole of each enantiomer onto the other one. Since at a given harmonic order the response of the two enantiomers may be separated into achiral and chiral components as $\mathbf{f}^{\mathrm{R}/L}_q=\mathbf{f}^{\mathrm{ach}}_q\pm\mathbf{f}^{\mathrm{ch}}_{q}$, we can separate them as $\mathbf{f}_q^{\mathrm{ach}}=(\mathbf{f}^R_q+\mathbf{f}^L_q)/2$ and $\mathbf{f}_q^{\mathrm{ch}}=(\mathbf{f}_q^{R}-\mathbf{f}^L_{q})/2$. Inserting these expressions into Eq. \ref{eq:mirsym}, we obtain
\begin{align}
    \mathbf{f}^{\mathrm{ach}}_q[\phi+\pi]&=\sigma_{\hat{\mathbf{e}}_\theta}\mathbf{f}_q^{\mathrm{ach}}[\phi],\\
    \mathbf{f}^{\mathrm{ch}}_q[\phi+\pi]&=-\sigma_{\hat{\mathbf{e}}_\theta}\mathbf{f}_q^{\mathrm{ch}}[\phi].
\end{align}
Note that these dynamical symmetries do not affect the yield of the harmonics. Combining these relations with the dynamical symmetry of Eq. ($\ref{eq:dynsym}$), we see that for an odd harmonic order the achiral component will be left invariant under a phase shift $\phi_{2\omega}\rightarrow\phi_{2\omega}+\pi$, while the chiral component will  flip sign. For an even harmonic order, the situation is reversed: the achiral component will reverse under a phase shift $\phi_{2\omega}\rightarrow\phi_{2\omega}+\pi$, and its chiral component will be invariant. To verify these considerations, we perform a Fourier analysis over the far-field profiles. Fig. \ref{fig:Fig6} shows the far-field spatially integrated real and imaginary parts of the harmonic signal for H22 (top row) and H23 (bottom row) for a varying phase $\phi_{2\omega}$. Panels (a) and (d) show the achiral response, while (b) and (e) to the chiral response, where solid and dashed lines corresponding respectively to the real and imaginary part of the signal. The trend confirms the dynamical symmetry analysis: in the case of the even harmonic, the achiral response is anti-symmetric under the shift $\phi_{2\omega}\rightarrow\phi_{2\omega}+\pi$, while the chiral response is symmetric. The opposite is true for the odd harmonic order. Thus, decomposing the harmonic signal in its Fourier components $c_q(n_{2\omega})$ fully disentangles the two contributions in the harmonic spectrum (panels c,f of Fig. \ref{fig:Fig6}), allowing for a background-free detection of molecular chirality that can be tuned to a given harmonic order depending on the parity of the Fourier component $c(n_{2\omega})$. 

In conclusion, we have shown that one of the main obstacles to the detection of chiral HHG driven by SCL, namely the weakness of the enantiosensitive harmonics relative to the achiral background, can be overcome by structuring the SCL beam to match the spatial profile of the field chirality to its intensity profile. Guided by this principle, which we quantified through a figure of merit, we showed that combining a tightly focused radially polarized beam at frequency $\omega$ with an azimuthally polarized beam at $2\omega$ yields a globally chiral vector beam (gCVB), whose chirality peaks close to the intensity maximum, giving a better alignment of chirality and intensity than previously proposed SCL configurations. We note that a similar configuration was recently proposed for perturbative enantiosensitive imaging by Rodriguez et al. \cite{Rodriguez:2026aa}, showing high sensitivity of chiral SFG radiation and further confirming the usefulness of tightly-focused vector beams in chiral spectroscopy.

Our simulations in fenchone show that gCVB drive even harmonics that are both highly enantiosensitive, with chiral dichroism reaching $\simeq150\%$, and comparable in intensity to the neighbouring odd harmonics, leading to a chiral dichroism of up to $\simeq57\%$ in the total harmonic yield. We traced this behaviour to the multiphoton pathways allowed by the dynamical symmetry of the field: the achiral response at even orders requires the weak $2\omega$ field while the chiral response does not, so that chiral and achiral amplitudes become comparable. Enantiosensitivity is also encoded in the phase of the even harmonics, which are emitted in antiphase by the two enantiomers over a large part of the beam, leading to markedly different far-field profiles. Finally, a Fourier analysis with respect to the two-colour phase separates the chiral and achiral contributions according to the parity of the Fourier component, providing a direct handle on the chiral response of a single enantiomer.

Radially and azimuthally polarized beams are now routinely generated with polarization converters \cite{Kong:2019aa}, and the numerical aperture considered here is compatible with standard focusing optics. We therefore expect gCVB to bring the observation of strong-field chiral HHG within experimental reach. 

\section*{Methods}

\subsection{Definition of the vector-vortex beams}

The vector Laguerre-Gaussian beams are described in the first post-paraxial approximation \cite{Gutierrez:2021aa}
\begin{equation}
    \mathbf{E}(\mathbf{r})=\left[\hat{\mathbf{e}}_{\perp}f(\mathbf{r})+\hat{\mathbf{e}}_zg(\mathbf{r})\right]e^{\text{i}kz},
\end{equation}
where $\hat{\mathbf{e}}_{\perp}$ lies in the $xy$ plane and $g(\mathbf{r})=(\text{i}/k)\hat{\mathbf{e}}_{\perp}\cdot\nabla_\perp f(\mathbf{r})$. Here $k=2\pi/\lambda$ and $\nabla_\perp=\left(\partial_x,\partial_y\right)$. Assuming the radial index of the Laguerre-Gaussian beam to be $p=0$, we explicitly have
\begin{eqnarray}
    f(\mathbf{r})&=&\mathcal{C} F\frac{1}{W_0}\sqrt{\frac{2^{|\ell|+1}}{\pi|\ell|!}}\left(\frac{x+\text{i}\,\mathrm{sgn}(\ell)y}{W_0}\right)^{|\ell|}\\
    &&\times\,\frac{e^{-\frac{1}{1-\text{i}z/z_R}\frac{r^2}{W^2_0}}}{(1-\text{i}z/z_R)^{|\ell|+1}}e^{\text{i}kz},\nonumber\\
    g(\mathbf{r})&=&\frac{\text{i}}{k}\left(-\text{i}\frac{k}{z+\text{i}z_R}\mathbf{e}_{\perp}\cdot{\mathbf{r}}+\right.\\
    &&\left.\frac{|\ell|}{r^2}\left(\hat{\mathbf{e}}_\perp+\text{i}\,\mathrm{sgn}(\ell)\hat{\mathbf{e}}_z\times\hat{\mathbf{e}}_\perp\right)\cdot\mathbf{r}\right)f(\mathbf{r})\nonumber,
\end{eqnarray}
where $z_R=\pi W^2_0/\lambda$ is the Rayleigh range and $W_0$ is the beam waist. $F$ is the electric field strength (in atomic units), and $\mathcal{C}=W_0\left(\frac{\pi|\ell|!}{2|\ell|^{|\ell|}\exp(-|\ell|)}\right)^{1/2}$ is a normalization constant that ensures the peak maximum of the electric field strength at $z=0$ corresponds to $F$. Introducing the circular polarization unit vectors $\hat{\mathbf{e}}_\pm=\left(\mathbf{e}_x\pm\text{i}\mathbf{e}_y\right)/\sqrt{2}$ ($\pm1$ correspond to LCP/RCP respectively), we denote accordingly a Laguerre-Gaussian beam carrying transverse SAM $\sigma=\pm1$ and OAM $\ell$ as $\mathbf{E}_{\ell}^{\sigma}(\mathbf{r})$. Azimuthally and radially polarized beams carrying an OAM $\ell_0$ are constructed from the CP Laguerre-Gaussian beams as \cite{Delasheras:2022aa}
\begin{eqnarray}
    \mathbf{E}_{\mathrm{RP}}(\mathbf{r})&=&\left[\mathbf{E}^{+1}_{\ell_0-1}(\mathbf{r})+\mathbf{E}^{-1}_{\ell_0+1}(\mathbf{r})\right]/\sqrt{2},\\
    \mathbf{E}_{\mathrm{AP}}(\mathbf{r})&=&\text{i}\left[\mathbf{E}^{-1}_{\ell_0+1}(\mathbf{r})-\mathbf{E}^{+1}_{\ell_0-1}(\mathbf{r})\right]/\sqrt{2}.
\end{eqnarray}
For $\ell_0=0$ the Cartesian components of the vector-vortex beams at the focus $z=0$ are given explicitly in terms of $r=\sqrt{x^2+y^2},\,\theta=\arctan(y/x)$ as
\begin{eqnarray}
    \mathbf{E}_{\mathrm{RP}}(r,\theta)&=&\frac{2\mathcal{C}F}{\sqrt{\pi}W^2_0}e^{-r^2/W^2_0}\\
    &&\times \left(r\cos\theta\mathbf{e}_x+r\sin\theta\mathbf{e}_y+\frac{2\text{i}(W^2_0-r^2)}{kW^2_0}\mathbf{e}_z\right),\nonumber\\
    \mathbf{E}_{\mathrm{AP}}(r,\theta)&=&\frac{2\mathcal{C}F}{\sqrt{\pi}W^2_0}e^{-r^2/W^2_0}\left(-r\sin\theta\mathbf{e}_x+r\cos\theta\mathbf{e}_y\right),
\end{eqnarray}
or in terms of their cylindrical components
\begin{eqnarray}
    \mathbf{E}_{\mathrm{RP}}(r,\theta)&=&\frac{2\mathcal{C}F}{\sqrt{\pi}W^2_0}e^{-r^2/W^2_0}\left[r\mathbf{e}_r+\frac{2\text{i}(W^2_0-r^2)}{kW^2_0}\mathbf{e}_z\right],\\
    \mathbf{E}_{\mathrm{AP}}(r,\theta)&=&\frac{2\mathcal{C}F}{\sqrt{\pi}W^2_0}e^{-r^2/W^2_0}r\mathbf{e}_\theta.
\end{eqnarray}
\subsection{Further details on the FoM}

When evaluating the FoM of Eq. (\ref{eq:FoM}), the Jacobian of the integral over the spatial region $\Omega$ depends on the different cases we consider. In particular, for the gCVB and CTL beams, we consider polar coordinates $(\rho,\theta)$ at the focus $z=0$ and an integral over the positive radial coordinate. The integral over the profiles is thus $\int d\rho\,\rho f(\rho)$. For the non-collinear case, the integral is over Cartesian coordinate and thus the integral over the profiles is $\int dx$.


\subsection{Semi-analytical SFA description}

To numerically simulate the HHG response of an ensemble of randomly oriented chiral molecules to an external field we use the approach described already in Refs. \cite{Ayuso:2019aa,Mayer:2024aa,Ayuso:2018aa,Ayuso:2021aa}. The harmonic dipole $\mathbf{D}(q\omega)$ at a given position $\mathbf{r}$ is calculated as
\begin{equation}
    \mathbf{D}(q\omega)=\int d\Omega\int_0^{2\pi}d\beta\,\mathbf{D}_{\Omega\beta}(q\omega).
\end{equation}
Here $\mathbf{D}_{\Omega\beta}$ is the harmonic dipole associated with a molecular orientation
characterized by the three Euler angles $(\theta,\phi,\beta)$, here denoted in terms of the solid angle $\Omega$ ($d\Omega=\sin\theta d\theta d\phi$) and angle $\beta$. We use a Lebedev quadrature for the solid angle $\Omega$ and a trapezoidal method for the angle $\beta$. We obtain a convergence of the angular grid for a Lebedev quadrature of degree 17 and 40 uniformly spaced points for the trapezoidal integration. In the Strong-Field Approximation the molecular dipole is given by
\begin{eqnarray}
    \mathbf{D}_{\Omega\beta}(q\omega)=\int d^3\mathbf{p}\int dt' \int dt\mathbf{d}^*\left(\hat{\mathrm{U}}^{-1}_{\Omega,\beta}\mathrm{Re}(\mathbf{k}(t'))\right)\nonumber\\
    \times\Upsilon\left(\hat{\mathrm{U}}^{-1}_{\Omega\beta}\mathrm{Re}(\mathbf{k}(t))\right)e^{-\text{i}S(\mathbf{p},t,t')},
\end{eqnarray}
where $\hat{\mathrm{U}}_{\Omega\beta}$ is the rotation matrix that transforms the molecular frame $(\mathbf{x}_M,\mathbf{y}_M,\mathbf{z}_M)$ into the laboratory frame $(\mathbf{x}_L,\mathbf{y}_L,\mathbf{z}_L)$, $\mathbf{d}^*=\hat{\mathrm{U}}_{\Omega\beta}\mathbf{d}^*_{\Omega\beta}$ is the recombination dipole in the laboratory frame with $\mathbf{d}^*(\mathbf{k})=\langle\Psi_0|\hat{\mathbf{r}}|\mathbf{k}\rangle$ and $\mathbf{k}(t)=\mathbf{p}+\mathbf{A}(t)$ is the kinetic momentum in the laboratory frame, $\Upsilon(\mathbf{k})=\left(I_p+\mathbf{k}(t)^2/2\right)\Psi_D(\mathbf{k})$, where $\Psi_D(\mathbf{k})$ is the Dyson orbital in momentum space of the molecule, and $S(\mathbf{p},t,t')=\frac{1}{2}\int_{t}^{t'}d\tau [\mathbf{p}+\mathbf{A}(\tau)]^2+I_pt-q\omega t'$ is the semi-classical action. To evaluate the harmonic dipole, we apply the saddle-point method (SPM) using Picard-Lefschetz theory \cite{Weber:2026aa,Weber:2026ab} and obtain it as a sum over the relevant quantum orbits
\begin{equation}
    \mathbf{D}_{\Omega\beta}(q\omega)=\sum_{s}C(t_s,t'_s)f(t_s,t'_s)\exp(-\text{i}S(t_s,t'_s)),
\end{equation}
where $t_s,t'_s$ are respectively the complex ionization and recombination times defined by the SPM equations
\begin{eqnarray}
    \frac{1}{2}\left[\mathbf{p}+\mathbf{A}(t_s)\right]^2&=&-I_p,\\
    \int_{t_s}^{t'_s}\left[\mathbf{p}+\mathbf{A}(t)\right]dt&=&0,\\
    \frac{1}{2}\left[\mathbf{p}+\mathbf{A}(t'_s)\right]^2&=&-I_p+q\omega,
\end{eqnarray}
with the saddle-point momentum $\mathbf{p}(t_s,t'_s)=-\int_{t_s}^{t'_s}\mathbf{A}(t)dt/(t'_s-t_s)$. The prefactor is given by
\begin{eqnarray}
    C(t_s,t'_s)=\frac{2\pi\text{i}}{\sqrt{\det(\mathrm{H}(t_s,t'_s))}}\left(\frac{2\pi}{(t'_s-t_s)}\right)^{3/2},
\end{eqnarray}
where $(\mathrm{H})_{ij}=\partial^2S(t_i,t_j)/\partial t_i\partial t_j$ is the Hessian matrix and
\begin{align}
    f(t_s,t'_s)&=\mathbf{d}^*(\hat{\mathrm{U}}_{\Omega\beta}\mathrm{Re}(\mathbf{k}(t'_s)))\Upsilon(\hat{\mathrm{U}}_{\Omega\beta}\mathrm{Re}(\mathbf{k}(t_s)),\\
    S(t_s,t'_s)&=\frac{1}{2}\int_{t_s}^{t'_s}d\tau[\mathbf{p}(t_s,t'_s)+\mathbf{A}(\tau)]^2+I_pt_s-q\omega t'_s.
\end{align}
To simulate the response, we consider a polar grid $(r,\theta)$ at $z=0$. Since gCVB pulses are cylindrically symmetric, and the field at a given angle $\theta$ can be found via $\mathbf{E}(r,\theta)=R_z(\theta)\mathbf{E}(r,\theta=0^{\circ})$, the simulations are done by discretizing the radial grid over a range $r\in[0,3W_0]$ on 150 uniformly spaced points and then finding the dipole moment at an angle $\theta$ by rotating harmonic dipole $\mathbf{D}(r,\theta)=R_z(\theta)\mathbf{D}(r,\theta=0^{\circ})$. To obtain the far-field harmonic response, we work calculate it via Fourier transform $\tilde{\mathbf{D}}(\mathbf{k})=\int d\mathbf{r}\,\mathbf{D}(\mathbf{r})\exp(\text{i}\mathbf{k}\cdot\mathbf{r})$ assuming the thin gas jet approximation. SFA simulations were performed on the CREATE cluster \cite{CREATE}.

\subsection{\textit{Ab-initio} calculation of the transition matrix elements}

The evaluation of the HHG response requires molecular parameters that we obtain here using \textit{ab-initio} methods. We take the optimized geometry of fenchone at the MP2(fc)/cc-pVTZ level from Ref. \cite{Cireasa:2015aa} and reoptimize the geometry at the same level using Gaussian16 \cite{Gauss16} for consistency. The Dyson orbital of fenchone is taken as the spin-orbital of the HOMO calculated at the SVWN/aug-cc-pVDZ level in Gaussian16 \cite{Gauss16}. Describing the cation at the UHF/aug-cc-pVTZ level, we obtain a vertical ionization potential of $\Delta\text{SCF}=E_{N-1}-E_N=7.89$ eV in agreement with \cite{Cireasa:2015aa}, close to the reported experimental value of $I_p=0.316$ a.u. (8.59 eV) \cite{Powis:2008aa}. In the simulations, we use the experimental value of the ionization potential. Gaussian16 simulations were performed on the CREATE cluster \cite{CREATE}. 
The recombination dipole $\mathbf{d}^*(\mathbf{k})$ is taken as the complex conjugate of the ionization dipole $\mathbf{d}(\mathbf{k})=\langle\mathbf{k}|\hat{\mathbf{r}}|\Psi_0\rangle$ between the Dyson orbital and the continuum wavefunctions calculated using the DFT-based Tiresia code \cite{Toffoli:2024aa,Decleva:2022aa} with the exchange correlation functional VWN \cite{Vosko:1980aa}. Convergence is monitored by calculating the total cross section and asymmetry parameters $\beta_1,\,\beta_2$ of the photoelectron angular distributions for a randomly oriented ensemble of chiral molecules $f(E,\theta)=\sigma_0(E)/4\pi \,\sum_i\beta_i(E)P_i(\cos\theta)$. In SI we report the comparison of the obtained cross sections against the experimental values reported in Ref. \cite{Nahon:2016aa}.





\section*{Acknowledgements}

The authors acknowledge fruitful discussions with Alexander G. L{\"o}hr, Aude Rodriguez and Laura Rego.
We are grateful to the UK Materials and Molecular Modelling Hub for computational resources, which is partially funded by EPSRC (EP/T022213/1, EP/W032260/1 and EP/P020194/1).  We acknowledge the CINECA award under the ISCRA initiative, for the availability of high performance computing resources and support. This work was funded by UK Research and Innovation (UKRI) under the UK government’s Horizon Europe funding guarantee [grant number EP/Z001390/1]. E.P. acknowledges Royal Society funding under URF\textbackslash
R1\textbackslash 211390. M.K. acknowledges Royal Society funding
under URF\textbackslash R1\textbackslash 231460.



\balance


\bibliographystyle{arthur} 
\bibliography{references}{}

\hfill 

\end{document}